\documentclass[11pt]{article}

\usepackage{amsmath}
\usepackage{graphicx}
\usepackage{indentfirst}
\usepackage{amssymb}
\usepackage{cite}
\usepackage{color}
\usepackage{subfigure}
\usepackage{varwidth}
\usepackage{subfigure}
\usepackage[colorlinks=true, linkcolor=red, citecolor=blue, urlcolor=magenta]{hyperref}
\usepackage{xcolor}
\usepackage{amsmath}
\usepackage{bm}
\usepackage[normalem]{ulem}

\begin{document}
	
\title{Optical Images of Anisotropic Neutron Stars under Different Illumination Models: A Comparison with Black Holes}

\date{}
\maketitle

\begin{center}
\author{Chen-Yu Yang}$^{a,c}$\footnote{E-mail:  chenyu\_yang2024@163.com},
\author{Dong-Ping Su}$^{b}$\footnote{E-mail: su\_dongping@outlook.com},
\author{Xiao-Xiong Zeng}$^{a}$\footnote{E-mail: xxzengphysics@163.com (Corresponding author)}
\\

\vskip 0.25in
$^{a}$\it{College of Physics and Optoelectronic Engineering, Chongqing Normal University, Chongqing 401331, People's Republic of China}\\
$^{b}$\it{School of Intelligent Engineering, Chongqing City Management University,\\Chongqing 401331, China}\\
$^{c}$\it{Department of Mechanics, Chongqing Jiaotong University, Chongqing 400000, People's Republic of China}\\
\end{center}

\vskip 0.6in
{\abstract{
We calculate optical images of a class of anisotropic neutron stars described by an analytical solution and compare them with the shadow of a Schwarzschild black hole. Using the metric components of the stellar spacetime, we consider two illumination models and assume that the stellar surface completely absorbs incident light. Under illumination by a celestial light source, increasing either the stellar radius $R$ or the dimensionless parameter $k$ enlarges the stellar contour and increases the Einstein ring radius. For a thin accretion disk, the intensity always peaks near the stellar surface. Increasing $R$ or $k$ enlarges the contour, and the observer inclination $\theta_o$ changes its shape. The neutron star and black hole images differ markedly at low inclinations and have similar overall shapes at high inclinations. However, at high inclinations, the neutron star has a substantially larger central dark region and an incomplete, less distinct arc in its lensed image. The redshift factor maps show pronounced blueshift at high inclinations. These features offer potential ways to distinguish anisotropic neutron stars from black holes through high-resolution imaging.
}}

\thispagestyle{empty}
\newpage
\setcounter{page}{1}


\section{Introduction}

Neutron stars are among the densest objects in the universe. A typical neutron star has a mass of about $1.5\,M_\odot$, a radius of about $12~\mathrm{km}$, and a central density $5$ to $10$ times the equilibrium density of neutrons and protons in laboratory nuclei~\cite{baym1979physics,enoto2019observational,kiziltan2013neutron}. Neutrons make up most of the nucleons, but the matter also contains some protons and enough electrons and $\mu$ leptons to maintain charge neutrality. Strange particles may appear at supranuclear densities~\cite{glendenning1985neutron,kaplan1986strange,kaplan1988kaon}, and a phase of deconfined quark matter may form~\cite{collins1975superdense}. Studies of neutron stars inform our understanding of gravitational waves~\cite{taylor1979measurements,weisberg2010timing}, black holes~\cite{potekhin2010physics}, and theoretical models of matter under extreme conditions~\cite{fortov2009extreme}. They also guide theoretical and observational work in astrophysics~\cite{yunes2022gravitational}. Numerous theoretical models describe the internal structure and state of matter of neutron stars~\cite{ray2003electrically,hinderer2008tidal,vidana2018short}.

Spherically symmetric solutions of the Einstein equations can accommodate anisotropic pressure, with different radial and tangential components. Pressure anisotropy has received considerable attention since the work of Bowers and Liang~\cite{bowers1974anisotropic} and Ruderman~\cite{ruderman1972pulsars}. The principal pressures can differ in sources described by field theory, such as the scalar fields of boson stars~\cite{schunck2003general}, as well as in strange matter at densities above those of neutron stars. Anisotropy can arise from a solid core, phase transitions, stellar rotation, magnetic fields, or mixtures of fluids. Herrera and Santos~\cite{herrera1997local} examined local anisotropy in self-gravitating systems. Ivanov~\cite{ivanov2002maximum} identified several mechanisms that generate pressure anisotropy in stellar models. Stellar rotation and the electromagnetic fields it generates can also enhance anisotropy. Chan et al.~\cite{chan1993dynamical} studied the rapid onset of dynamical instability in compact stars in the presence of radiation and pressure anisotropy. Maharaj and Maartens~\cite{maharaj1989anisotropic} modeled anisotropic compact stars in general relativity assuming uniform energy density. In their relativistic models of dense neutron stars, Heintzmann and Hillebrandt~\cite{heintzmann1975neutron} examined how pressure anisotropy affects the maximum stellar mass. Further studies of anisotropic matter in compact stars can be found in Refs.~\cite{patel1995exact,singh2020anisotropic,murad2016some,chaisi2005compact,bhar2019anisotropic}. We focus on the analytical model of anisotropic neutron stars proposed by Solanki and Thakore~\cite{solanki2021new}. The model adopts physically reasonable forms for the metric potentials and radial pressure, so that the model quantities remain regular throughout the spacetime. Its equation of state is approximately linear. We use this model to study the optical appearance of these stars.

Advances in high-resolution imaging, particularly the images produced by the Event Horizon Telescope (EHT)~\cite{akiyama2019first1,akiyama2019first2,akiyama2019first3,akiyama2019first4,akiyama2019first5,akiyama2019first6}, have furthered observational studies of black hole shadows and spurred work on the optical images of other compact objects~\cite{yang2026distinguishing1,shaikh2019can,huang2023light,huang2024images,hou2024new,wang2026geodesics}. Black holes and other compact objects can produce similar images. For example, when the objects are illuminated by their own accretion disks, strong gravitational lensing can produce a bright ring surrounding a region of reduced central intensity~\cite{li2026observational}. Such a ring is consistent with the morphology observed by the EHT. The uncertainties in current EHT images have thus motivated studies of black hole mimickers~\cite{lemos2008black,mazza2021novel,sathyaprakash2019extreme,yang2026distinguishing2}. The images can also differ substantially. Some compact objects can produce multiple photon rings, whereas others can produce images without a photon ring~\cite{wielgus2020reflection,tsukamoto2021gravitational,olmo2022new}. These differences could help distinguish compact objects through optical imaging.

Black hole shadow studies have used several accretion models, including spherical accretion~\cite{narayan2019shadow,zeng2020shadows,heydari2023shadows} and geometrically and optically thin accretion disks~\cite{he2025observational,zeng2022shadows,li2021shadows}. A separate approach uses wave optics to model holographic Einstein rings~\cite{hashimoto2020imaging,aslam2024holographic,zeng2025schwarzschild}. Like black holes, neutron stars can accrete substantial amounts of surrounding matter. The gravitational and thermonuclear energy released in this process can make neutron stars bright sources of X-rays~\cite{lipunov1992astrophysics}. The accreted matter can form a disk that substantially alters the star's optical appearance. Although black hole shadows have been studied extensively, optical images of neutron stars have received less attention. Here we examine the optical images of a class of anisotropic neutron stars illuminated by a celestial light source or a thin accretion disk and compare them with those of a Schwarzschild black hole.

This paper is organized as follows. Sec.~\ref{sec2} constructs the analytical metric for the anisotropic neutron star. Sec.~\ref{sec3} derives the equations of motion for light rays and analyzes images obtained with a celestial light source. Sec.~\ref{sec4} introduces the thin accretion disk model and presents optical images and redshift factor distributions. Sec.~\ref{sec5} discusses and summarizes the results. We adopt the metric signature $(-,+,+,+)$ and, unless stated otherwise, use geometrized units with $c=G=1$. In the numerical calculations, length, time, and mass are expressed in $\mathrm{km}$.

\section{Analytical Metric Construction}\label{sec2}

We adopt the following form for the interior metric of a static, spherically symmetric neutron star
\begin{equation}
	ds^2=-e^{\nu(r)}dt^2+e^{\lambda(r)}dr^2
	+r^2\left(d\theta^2+\sin^2\theta\,d\phi^2\right),
	\label{eq:ns_metric_internal}
\end{equation}
where $\nu(r)$ and $\lambda(r)$ depend only on the radial coordinate $r$. For an anisotropic matter distribution, the stress-energy tensor is
\begin{equation}
	T^{i}{}_{j}=\mathrm{diag}\!\left(-\rho,p_r,p_t,p_t\right),
	\label{eq:ns_stress_tensor}
\end{equation}
where $\rho$ is the energy density, and $p_r$ and $p_t$ are the radial and tangential pressures, respectively. An isotropic fluid satisfies $p_r=p_t$, whereas the two pressures generally differ in an anisotropic fluid. Since we are interested in the spacetime metric for optical imaging, we consider only the $rr$ component of the Einstein equations,
\begin{equation}
	8\pi p_r
	=
	e^{-\lambda}\left(\frac{1}{r^2}+\frac{\nu'}{r}\right)
	-\frac{1}{r^2},
	\label{eq:ns_einstein_rr}
\end{equation}
where the prime denotes differentiation with respect to $r$.

To obtain an analytical interior solution, we choose the radial metric component to have the following form~\cite{solanki2021new},
\begin{equation}
	e^{\lambda(r)}
	=
	\frac{1+\dfrac{r^2}{R^2}}
	{1-k\dfrac{r^2}{R^2}}
	=
	g_{rr}^{\rm(in)}(r),
	\label{eq:ns_lambda_ansatz}
\end{equation}
where $k$ is a dimensionless model parameter and $R$ is the neutron star radius, which has dimensions of length in geometrized units. The radial metric component remains regular inside the star for $0<r<R$ and $k<1$. Eq.~\eqref{eq:ns_einstein_rr} then gives
\begin{equation}
	\nu'
	=
	e^{\lambda}(8\pi p_r)r
	+\frac{e^{\lambda}-1}{r}.
	\label{eq:ns_nuprime_general}
\end{equation}
For the radial pressure, we adopt the following profile~\cite{solanki2021new}
\begin{equation}
	8\pi p_r
	=
	\frac{p_0}{R^2}
	\frac{
		\left(1-k\dfrac{r^2}{R^2}\right)
		\left(1-\dfrac{r^2}{R^2}\right)}
	{\left(1+\dfrac{r^2}{R^2}\right)^2},
	\label{eq:ns_pr_ansatz}
\end{equation}
where $p_0$ is another dimensionless parameter. At the center, the radial pressure satisfies
$p_r(0)=p_0/(8\pi R^2)$, and at the stellar surface it satisfies $p_r(R)=0$. Substituting Eqs.~\eqref{eq:ns_lambda_ansatz} and \eqref{eq:ns_pr_ansatz} into Eq.~\eqref{eq:ns_nuprime_general} and integrating with respect to $r$ gives the interior time component of the metric,
\begin{equation}
	g_{tt}^{\rm(in)}(r)
	=
	-C\left(1+\frac{r^2}{R^2}\right)^{p_0}
	\left(1-k\frac{r^2}{R^2}\right)^{-\frac{1+k}{2k}}
	\exp\!\left(-\frac{p_0 r^2}{2R^2}\right),
	\label{eq:ns_gtt_internal}
\end{equation}
where $C$ is an integration constant. The analytical model for an anisotropic neutron star is based on the two ansätze in Eqs.~\eqref{eq:ns_lambda_ansatz} and \eqref{eq:ns_pr_ansatz}.

Outside the star, we use the Schwarzschild solution. Its time and radial metric components are
\begin{equation}
	g_{tt}^{\rm(out)}(r)
	=
	-\left(1-\frac{2M}{r}\right),
	\qquad
	g_{rr}^{\rm(out)}(r)
	=
	\left(1-\frac{2M}{r}\right)^{-1},
	\label{eq:ns_metric_components_external}
\end{equation}
where $M$ is the neutron star mass. At the stellar surface $r=R$, the interior solution and the exterior Schwarzschild solution must satisfy the junction conditions~\cite{liang2023differential}. The matching condition
$g_{rr}^{\rm(in)}(R)=g_{rr}^{\rm(out)}(R)$
gives
\begin{equation}
	\frac{M}{R}=\frac{1+k}{4}.
	\label{eq:ns_mass_radius_relation}
\end{equation}
The matching condition
$g_{tt}^{\rm(in)}(R)=g_{tt}^{\rm(out)}(R)$ fixes the integration constant,
\begin{equation}
	C
	=
	\frac{1-k}{2}\,
	2^{-p_0}
	(1-k)^{\frac{1+k}{2k}}
	e^{p_0/2}.
	\label{eq:ns_c_constant}
\end{equation}
The metric components that satisfy continuity at the stellar surface are
\begin{equation}
	g_{tt}(r)=
	\begin{cases}
		-C\left(1+\dfrac{r^2}{R^2}\right)^{p_0}
		\left(1-k\dfrac{r^2}{R^2}\right)^{-\frac{1+k}{2k}}
		\exp\!\left(-\dfrac{p_0 r^2}{2R^2}\right),
		& 0\le r\le R,\\[1.2em]
		-\left(1-\dfrac{2M}{r}\right),
		& r\ge R,
	\end{cases}
	\label{eq:ns_gtt_final}
\end{equation}
and
\begin{equation}
	g_{rr}(r)=
	\begin{cases}
		\dfrac{1+\dfrac{r^2}{R^2}}
		{1-k\dfrac{r^2}{R^2}},
		& 0\le r\le R,\\[1.2em]
		\left(1-\dfrac{2M}{r}\right)^{-1},
		& r\ge R.
	\end{cases}
	\label{eq:ns_grr_final}
\end{equation}

\begin{figure}[!h]
	\centering
	\subfigure[$-g_{tt}$]{\includegraphics[width=0.4\textwidth]{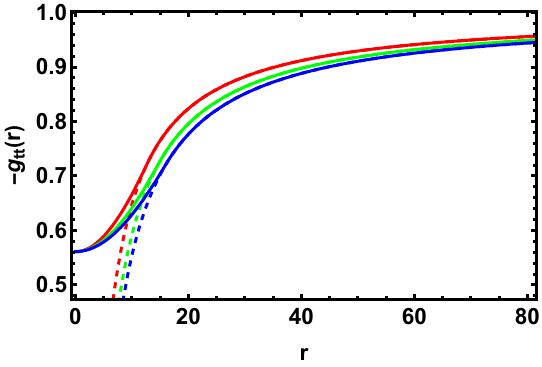}}
	\subfigure[$g_{rr}$]{\includegraphics[width=0.4\textwidth]{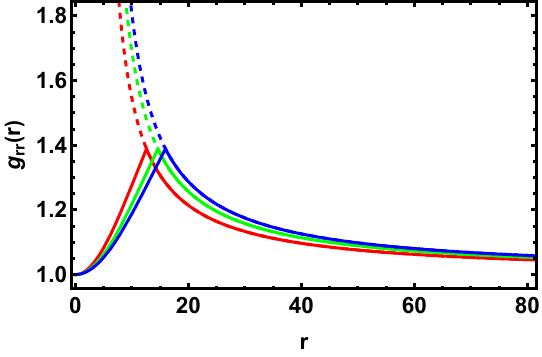}}
	
	\caption{Metric functions as a function of the radial coordinate $r$. Solid curves show the neutron star metric components, and dashed curves show the Schwarzschild components for the corresponding masses. We fix $k=-0.44$ and $p_0=0.09$. The red, green, and blue curves correspond to $R=12.6, 14.6, 15.95$, respectively.}
	\label{fig1}
\end{figure}

\begin{figure}[!h]
	\centering
	\subfigure[$-g_{tt}$]{\includegraphics[width=0.4\textwidth]{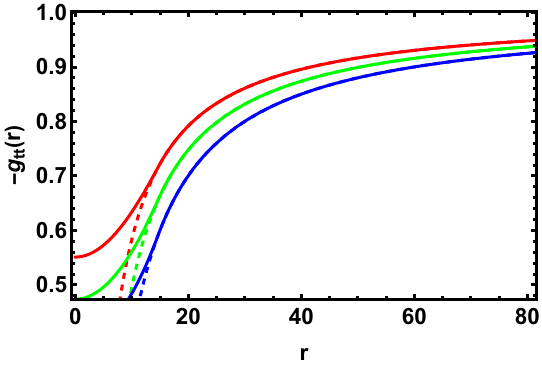}}
	\subfigure[$g_{rr}$]{\includegraphics[width=0.4\textwidth]{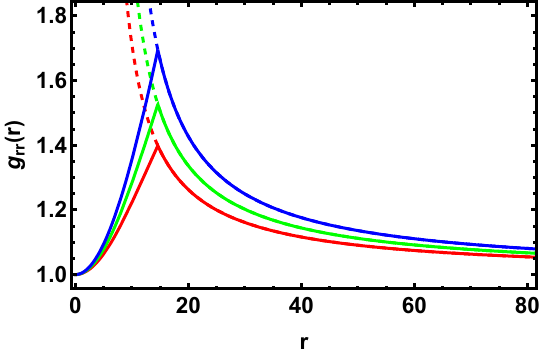}}
	
	\caption{Metric functions as a function of the radial coordinate $r$. Solid curves show the neutron star metric components, and dashed curves show the Schwarzschild components for the corresponding masses. We fix $R=14.6$ and $p_0=0.12$. The red, green, and blue curves correspond to $k=-0.43, -0.31, -0.18$, respectively.}
	\label{fig2}
\end{figure}

The metric functions in Eqs.~\eqref{eq:ns_gtt_final} and \eqref{eq:ns_grr_final} depend on the neutron star radius $R$ and the dimensionless parameters $p_0$ and $k$. We vary $R$ and $k$ in separate sets of simulations to assess their effects on the optical images. Observations indicate that many neutron stars have radii between $10$ and $20~\mathrm{km}$. For the first set, we fix $k=-0.44$ and $p_0=0.09$ and choose $R = 12.6,\,14.6,\,15.95$ for the quiescent neutron star binary in M13~\cite{gendre2003discovery}, X7 in 47 Tucanae~\cite{heinke2006hydrogen}, and the neutron star in M28~\cite{weisskopf2004chandra}, respectively. For the second set, we fix $p_0=0.12$ and $R=14.6$ and take $k=-0.43, -0.31, -0.18$. Eq.~\eqref{eq:ns_mass_radius_relation} gives the neutron star mass. At fixed $k$, varying $R$ changes $M$ while keeping $M/R$ constant. Figs.~\ref{fig1} and \ref{fig2} show $-g_{tt}$ and $g_{rr}$ as functions of the radial coordinate $r$. Solid curves show the neutron star metric components, and dashed curves show the Schwarzschild components for the corresponding masses. Compared with the Schwarzschild metric, the neutron star interior metric is regular at the center.

\section{Celestial Light Source Illumination}\label{sec3}

In this section, we investigate the optical images of neutron stars illuminated by a celestial light source. To derive the equations of motion for light rays near the star, we rewrite the static, spherically symmetric metric as
\begin{equation}
	ds^2 = -A(r)\,dt^2 + B(r)^{-1}\,dr^2 + r^2\,d\theta^2 + r^2 \sin^2\theta\,d\phi^2,
	\label{eq:metric_spherical}
\end{equation}
where $A(r)=-g_{tt}(r)$ and $B(r)=[g_{rr}(r)]^{-1}$. The equations of motion for photons follow from the Euler--Lagrange equations
\begin{equation}
	\frac{d}{d\lambda}\left(\frac{\partial L}{\partial \dot{x}^{\mu}}\right) = \frac{\partial L}{\partial x^{\mu}},
	\label{eq:euler_lagrange}
\end{equation}
where $x^{\mu} = \{t,r,\theta,\phi\}$ and a dot denotes differentiation with respect to the affine parameter $\lambda$. For photon trajectories, the null condition gives
\begin{align}
	L &= \frac{1}{2} g_{\mu\nu} \dot{x}^{\mu} \dot{x}^{\nu} \notag\\
	&= \frac{1}{2} \left[-A(r) \dot{t}^2 + \frac{1}{B(r)} \dot{r}^2
	+ r^2 \dot{\theta}^2 + r^2 \sin^2\theta \dot{\phi}^2 \right] = 0.
	\label{eq:lagrangian}
\end{align}
Since the metric is independent of $t$ and $\phi$, $\partial_t$ and $\partial_\phi$ are Killing vector fields. By spherical symmetry, we choose the equatorial plane as the orbital plane, with $\theta = \pi/2$ and $\dot{\theta} = 0$. The conserved energy and angular momentum are then
\begin{equation}
	\mathcal{E} = -\frac{\partial L}{\partial \dot{t}} = A(r) \dot{t}, \qquad
	\mathcal{L} = \frac{\partial L}{\partial \dot{\phi}} = r^2 \dot{\phi}.
\end{equation}
For nonradial rays, setting $\mathcal{L} = 1$ gives the remaining components of the geodesic tangent vector
\begin{equation}
	\dot{t} = \frac{1}{\mathcal{I}\,A(r)}, \qquad
	\dot{r} = \pm\sqrt{\frac{1}{\mathcal{I}^2}\frac{B(r)}{A(r)} - \frac{B(r)}{r^2}}, \qquad
	\dot{\phi} = \frac{1}{r^2},
\end{equation}
where $\mathcal{I}$ is the photon impact parameter.

\begin{figure}[!h]
	\centering
	\subfigure[Schwarzschild black hole]{\includegraphics[width=0.4\textwidth]{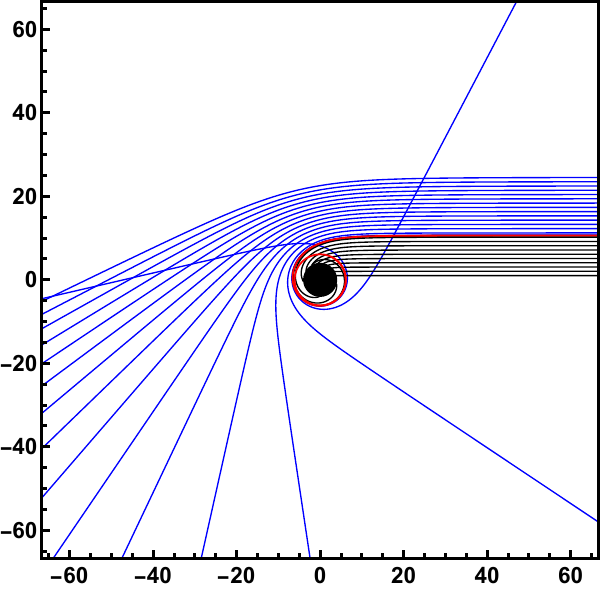}}
	\subfigure[Neutron star]{\includegraphics[width=0.4\textwidth]{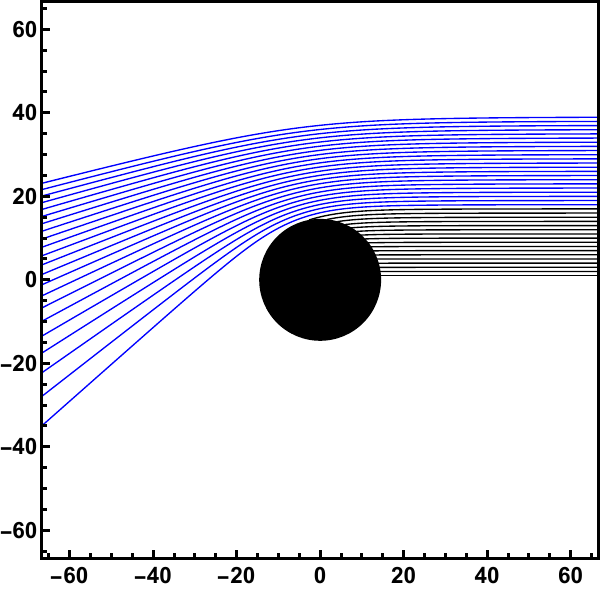}}
	
	\caption{Light ray trajectories near a Schwarzschild black hole and a neutron star. The neutron star parameters are $R=14.6$, $p_0=0.09$, and $k=-0.44$. Both objects have mass $M=2.044$. The black disks in the left and right panels have radii $2M$ and $R$, respectively.}
	\label{fig:ray_trajectories}
\end{figure}

Fig.~\ref{fig:ray_trajectories} shows photon trajectories near a Schwarzschild black hole and a neutron star of the same mass. The trajectories are plotted in polar coordinates $(r,\phi)$. Blue curves represent rays that escape to infinity, and black curves represent absorbed rays. For the Schwarzschild black hole, the critical impact parameter is $\mathcal{I}_{\rm ph}=3\sqrt{3}M$. The red curve shows a ray with $\mathcal{I}=\mathcal{I}_{\rm ph}$ that spirals toward the unstable circular null orbit at $r_{\rm ph}=3M$. For the neutron star, light rays that reach the surface at $r=R$ are absorbed. Since $R>3M$, there is no unstable circular null orbit in the neutron star's exterior spacetime. The rays therefore either reach the stellar surface or escape to infinity.

To construct optical images of the neutron star, we first specify an observer in the spacetime. We choose a zero-angular-momentum observer (ZAMO). In the coordinate basis $(\partial_t, \partial_r, \partial_\theta, \partial_\phi)$, the locally orthonormal tetrad near the observer has components
\begin{equation}
	e_{(\mu)}^{\ \nu} = \mathrm{diag}\left(\frac{1}{\sqrt{-g_{tt}}},\,-\frac{1}{\sqrt{g_{rr}}},\,\frac{1}{\sqrt{g_{\theta\theta}}},\,-\frac{1}{\sqrt{g_{\phi\phi}}}\right),
	\label{eq:local_frame}
\end{equation}
where $e_{(0)}$ is the timelike basis vector and $e_{(i)}$ are the spacelike basis vectors. There is freedom in choosing the tetrad, and different choices are related by Lorentz transformations. We introduce celestial coordinates $(\Theta,\Phi)$ to describe the direction of a light ray in the observer's frame~\cite{zeng2025kerr}. In the local frame of Eq.~\eqref{eq:local_frame}, the tangent vector to the photon geodesic takes the form
\begin{equation}
	\dot{\mathbf{S}} = -e_{(0)} + e_{(1)}\cos\Theta + e_{(2)}\sin\Theta\cos\Phi + e_{(3)}\sin\Theta\sin\Phi.
	\label{eq:S_vector_local}
\end{equation}
In the coordinate basis, the same tangent vector is
\begin{equation}
	\dot{\mathbf{S}} = \dot{t}\,\partial_t + \dot{r}\,\partial_r + \dot{\theta}\,\partial_\theta + \dot{\phi}\,\partial_\phi.
	\label{eq:S_vector_general}
\end{equation}
Eqs.~\eqref{eq:local_frame}--\eqref{eq:S_vector_general} give a one-to-one correspondence between the photon four-momentum and its celestial coordinates. These relations provide the first-order differential equations and initial conditions needed to integrate the photon trajectories numerically and construct the images.

To image the neutron star with the celestial sphere model, we use a fisheye camera model to project the celestial coordinates onto the observer's image plane. This projection is suitable for constructing images over a wide field of view~\cite{hu2021qed,he2025shadow,zheng2025shadows,zhong2021qed}. We then generate the images by backward ray tracing, integrating photon trajectories from the observer toward the source region. This substantially reduces the computational cost by avoiding the many rays that miss the observer when traced forward from the source~\cite{yang2026shadow,wang2026semianalytical,yang2025shadow,zeng2025probing,huang2024coport}. For a ray that reaches the celestial sphere, its point of arrival uniquely determines the pixel color. We stop the integration when a ray reaches the stellar surface at $r=R$. This surface cutoff is motivated by three considerations. First, the dense nuclear matter of the neutron star interior is effectively opaque to electromagnetic radiation, so photons that enter the star are unlikely to escape~\cite{lattimer2001neutron,lattimer2004physics}. Second, we trace photons only through the exterior spacetime to isolate the effect of curvature on their geodesics. This treatment omits full radiative transfer and uses the surface at $R$ as an optically thick boundary. Third, stopping the integration at the surface avoids unphysical numerical results in regions of extreme spacetime curvature and substantially improves the numerical stability of the imaging calculation.

\begin{figure}[!h]
	\centering
	\subfigure[$R=12.6$]{\includegraphics[width=0.24\textwidth]{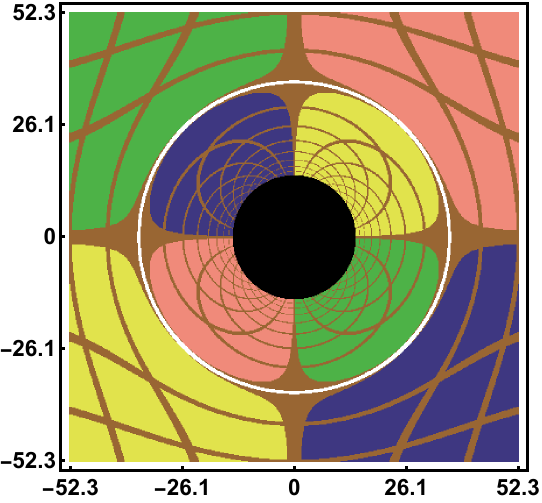}}
	\subfigure[$R=14.6$]{\includegraphics[width=0.24\textwidth]{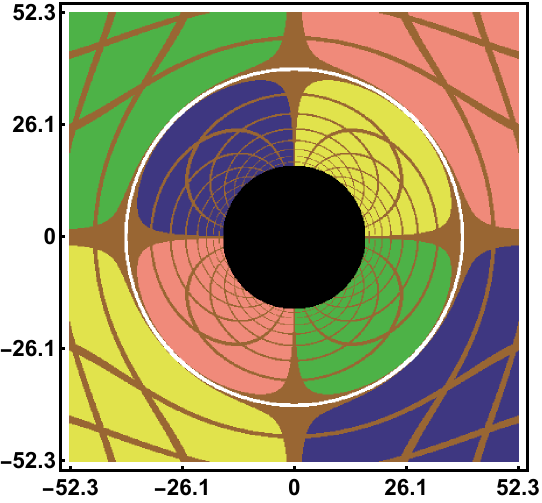}}
	\subfigure[$R=15.95$]{\includegraphics[width=0.24\textwidth]{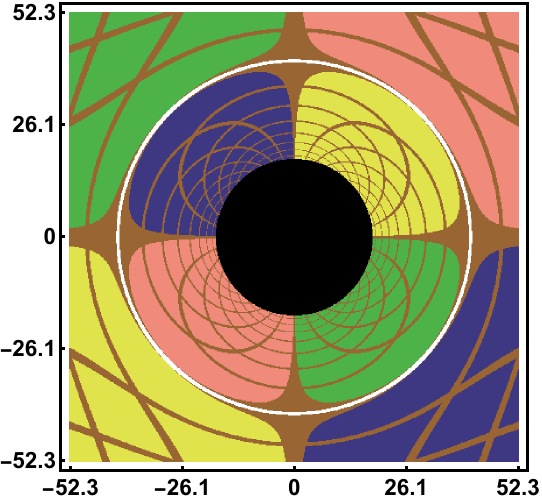}}
	
	\caption{Optical images of the neutron star illuminated by a celestial light source. We fix $k=-0.44$, $p_0=0.09$, $r_o=200$, $\theta_o=20^\circ$, and $\beta_{\rm{fov}}=30^\circ$.}
	\label{fig3}
\end{figure}

\begin{figure}[!h]
	\centering
	\subfigure[$k=-0.43$]{\includegraphics[width=0.24\textwidth]{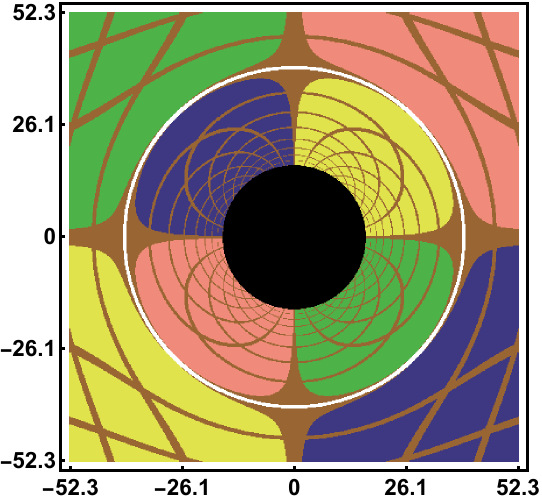}}
	\subfigure[$k=-0.31$]{\includegraphics[width=0.24\textwidth]{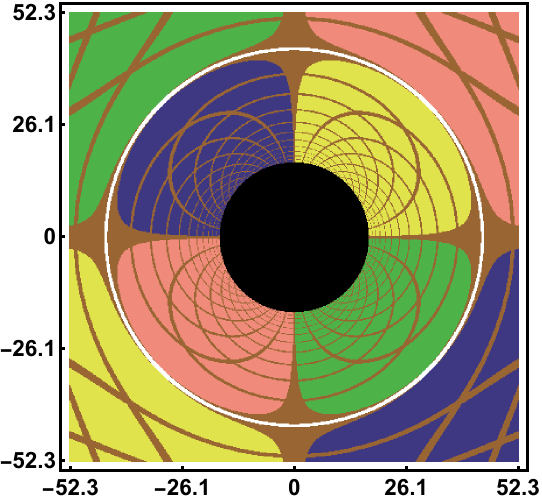}}
	\subfigure[$k=-0.18$]{\includegraphics[width=0.24\textwidth]{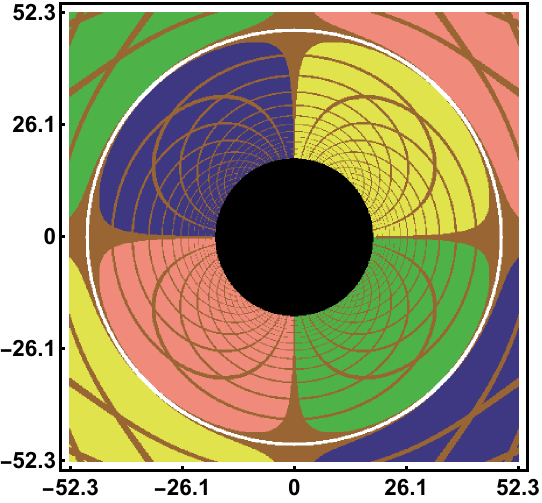}}
	
	\caption{Optical images of the neutron star illuminated by a celestial light source. We fix $R=14.6$, $p_0=0.12$, $r_o=200$, $\theta_o=20^\circ$, and $\beta_{\rm{fov}}=30^\circ$.}
	\label{fig4}
\end{figure}

Figs.~\ref{fig3} and \ref{fig4} show the numerical results for an observer distance $r_o=200$, an observer inclination $\theta_o=20^\circ$, and a field of view $\beta_{\rm{fov}}=30^\circ$. We use this setup to examine how the optical images change with the stellar radius $R$ and the dimensionless parameter $k$. The celestial sphere is divided into four quadrants, each assigned a different color for visibility. A white light source at the junction of the four quadrants allows us to study the Einstein ring formed by gravitational lensing. The neutron star is at the center of the sphere. Each image contains a black disk bounded by the stellar contour because the surface absorbs the rays that reach it. Gravitational lensing produces the Einstein ring outside this contour. The static, spherically symmetric metric in Eq.~\eqref{eq:metric_spherical} gives a circular stellar contour, and the celestial background shows no effects of frame dragging, as in images of a static black hole. Increasing either $R$ or $k$ enlarges both the stellar contour and the Einstein ring.

\section{Thin Accretion Disk Illumination}\label{sec4}

As in black hole imaging, both the spacetime geometry and the surrounding accretion flow shape the optical images of a neutron star. We adopt a geometrically and optically thin accretion disk to focus on gravitational effects while avoiding the complexities of detailed radiative transfer and magnetohydrodynamics~\cite{gralla2019black,hou2022image}. This model captures the essential features of the emitting disk and allows us to examine the optical features near the star.

\subsection{Thin Accretion Disk Model}

We take the thin accretion disk in the equatorial plane to be the sole light source. A ray can cross the disk several times, and each crossing contributes to the total intensity. Neglecting reflection and the thickness of the disk, we sum the contributions from all the crossings to obtain the observed intensity on the screen,
\begin{equation}
	\mathcal{I}_{\nu_o} = \sum_{n=1}^{N_{\rm max}} \mathcal{G}_n^3 \mathcal{J}_n, \label{eq:I}
\end{equation}
where $\nu_o$ is the observed frequency, $n=1,\dots, N_{\rm max}$ indexes the crossings of the ray through the accretion disk, $\mathcal{G}$ is the redshift factor, and $\mathcal{J}$ is the emissivity. We classify the images by the crossing number $n$. The contribution with $n=1$ forms the direct image, the contribution with $n=2$ forms the lensed image, and the contributions with $n \ge 3$ form the higher-order images~\cite{li2025shadow,yang2026observational1}. The redshift factor $\mathcal{G}$ is
\begin{equation}
	\mathcal{G} = -\frac{1}{u^\mu g_{\mu\nu} p^\nu}, \label{eq:G}
\end{equation}
where $p^\nu$ is the photon four-momentum and $u^\mu$ is the four-velocity of the accretion flow. We assume the flow follows timelike circular orbits with covariant four-velocity
\begin{equation}
	u_\mu=\left(-\sqrt{\frac{2g_{tt}^2}{r\partial_r g_{tt}-2g_{tt}}},0,0,\sqrt{\frac{r^3 \partial_r g_{tt}}{2g_{tt}-r\partial_r g_{tt}}}\right).
\end{equation}
The redshift factor $\mathcal{G}$ strongly affects the intensity $\mathcal{I}_{\nu_o}$~\cite{rosa2022shadows,rosa2023imaging}. The factor $\mathcal{G}$ includes both Doppler and gravitational redshift. The Doppler contribution dominates the intensity patterns in the images, while gravitational redshift reflects the effect of the strong gravitational field on the paths of light rays. For the emissivity $\mathcal{J}$, we adopt a radial profile based on the Johnson $S_U$ distribution~\cite{gralla2020shape}
\begin{equation}
	\mathcal{J} = \frac{ \exp \left[ -\frac12 \left( a_1 + \operatorname{arcsinh}\frac{r-a_2}{a_3} \right)^2 \right] }{ \sqrt{ (r-a_2)^2 + a_3^2 } }, \label{eq:J}
\end{equation}
where $a_1$, $a_2$, and $a_3$ are accretion disk parameters. The parameter $a_1$ sets the rate at which the intensity rises from infinity toward its peak, $a_2$ sets the location of the peak, and $a_3$ controls the width of the profile. Eq.~\eqref{eq:J} was originally used to match the results of general relativistic magnetohydrodynamic (GRMHD) simulations of a Kerr black hole. Here we set $a_1=0$, $a_2=6M$, and $a_3=M$.

In the simulations, we use Eq.~\eqref{eq:G} with $g_{\mu\nu}$ evaluated at $(0,r,\pi/2,0)$. Given the camera model, the pixel grid, and the field of view $\beta_{\rm{fov}}$, we first solve the photon equations of motion numerically by ray tracing. We then combine the redshift factor in Eq.~\eqref{eq:G} with the emission model in Eq.~\eqref{eq:J} to construct the optical images seen by the observer~\cite{yang2026observational2,zeng2025optical}. As before, we assume that the neutron star absorbs light rays at its surface $R$. Rays that reach the surface without crossing the accretion disk correspond to black pixels.

\subsection{Numerical Simulation Results}
\begin{figure}[!h]
	\centering
	\subfigure[$R=12.6,\theta_o=0^\circ$]{\includegraphics[width=0.24\textwidth]{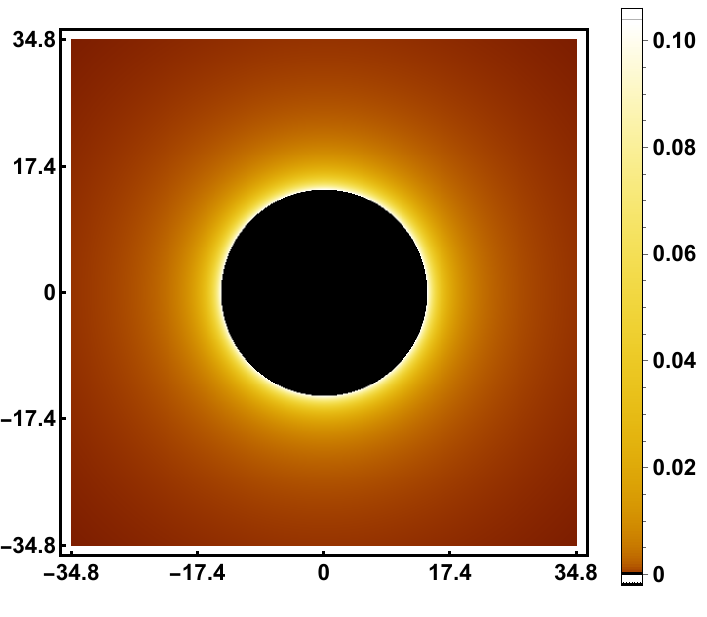}}
	\subfigure[$R=14.6,\theta_o=0^\circ$]{\includegraphics[width=0.24\textwidth]{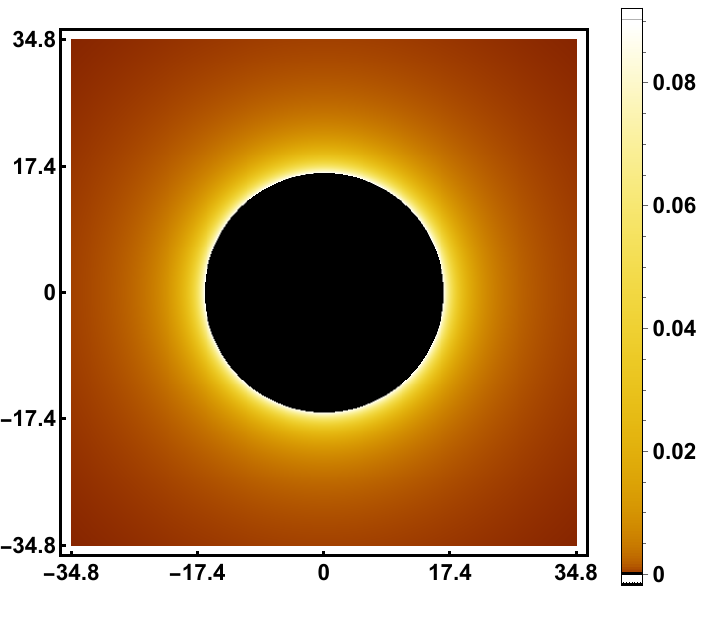}}
	\subfigure[$R=15.95,\theta_o=0^\circ$]{\includegraphics[width=0.24\textwidth]{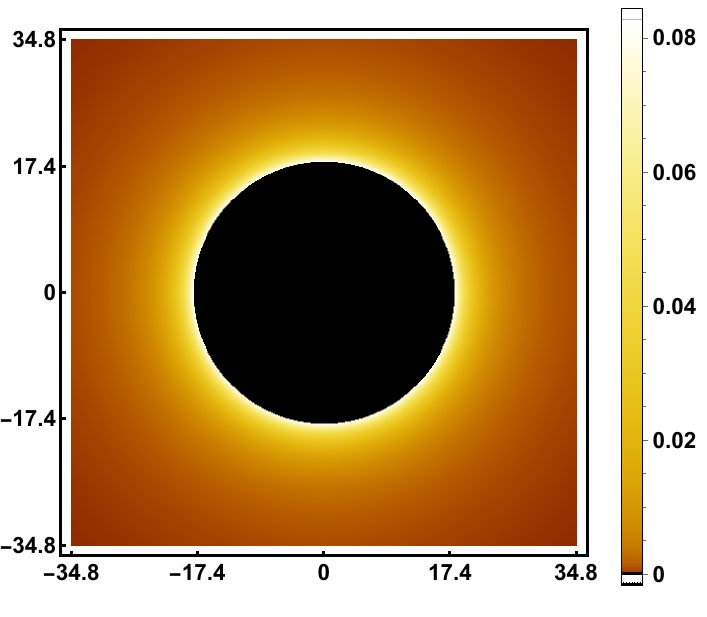}}
	
	\subfigure[$R=12.6,\theta_o=20^\circ$]{\includegraphics[width=0.24\textwidth]{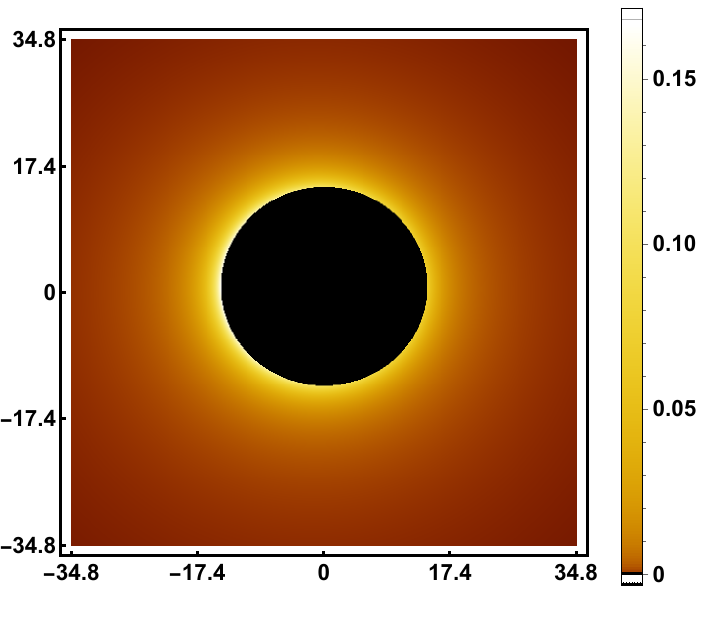}}
	\subfigure[$R=14.6,\theta_o=20^\circ$]{\includegraphics[width=0.24\textwidth]{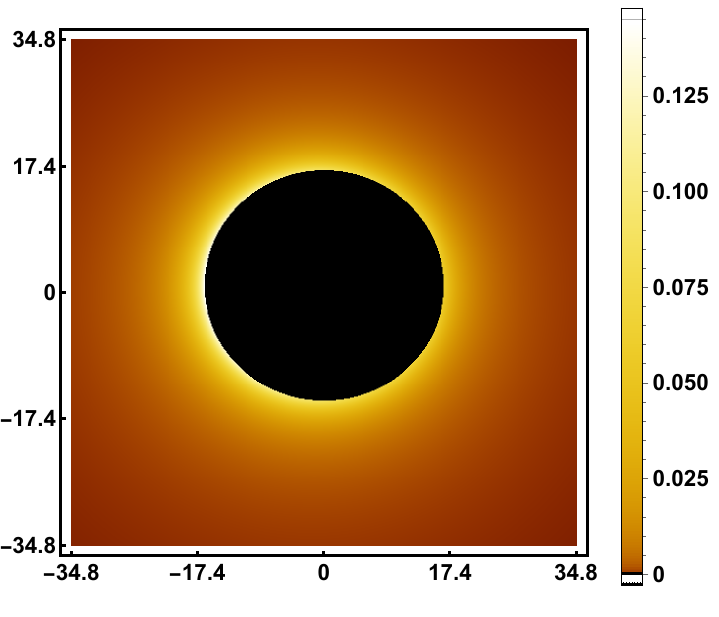}}
	\subfigure[$R=15.95,\theta_o=20^\circ$]{\includegraphics[width=0.24\textwidth]{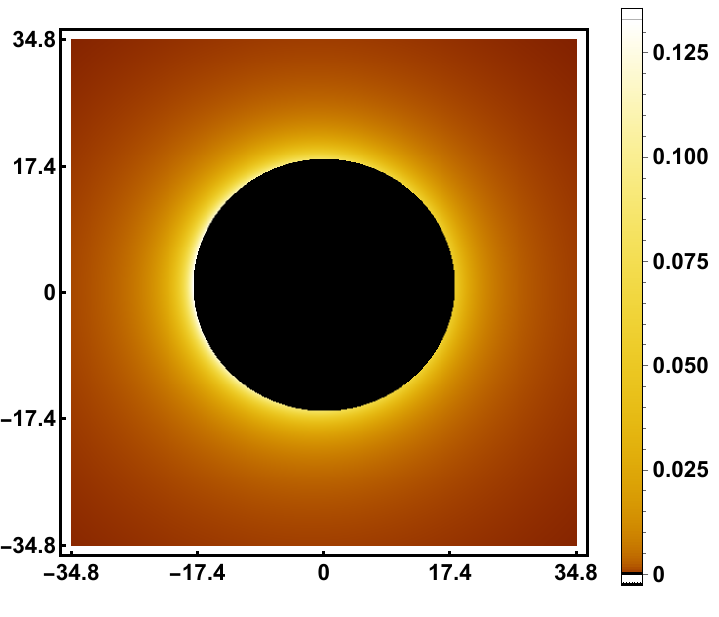}}
	
	\subfigure[$R=12.6,\theta_o=75^\circ$]{\includegraphics[width=0.24\textwidth]{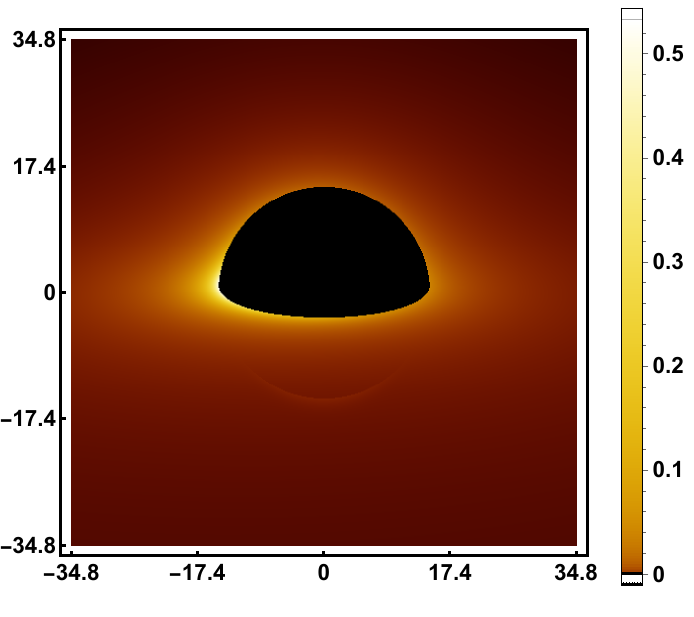}}
	\subfigure[$R=14.6,\theta_o=75^\circ$]{\includegraphics[width=0.24\textwidth]{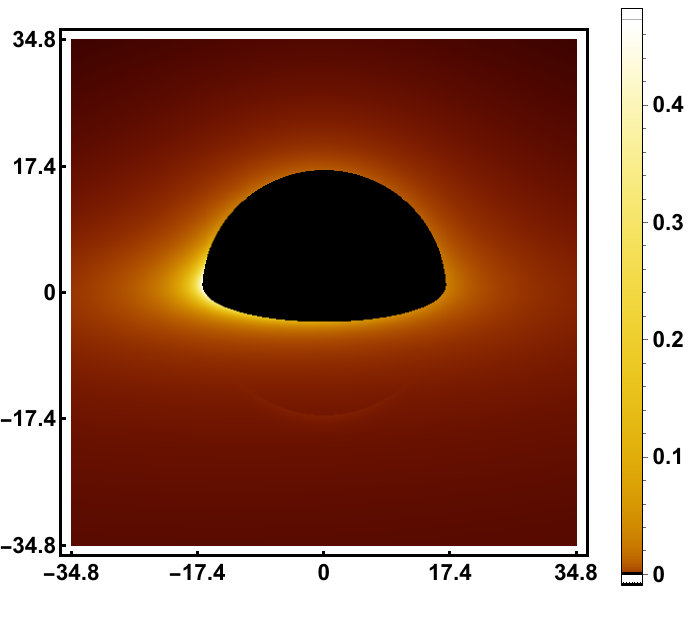}}
	\subfigure[$R=15.95,\theta_o=75^\circ$]{\includegraphics[width=0.24\textwidth]{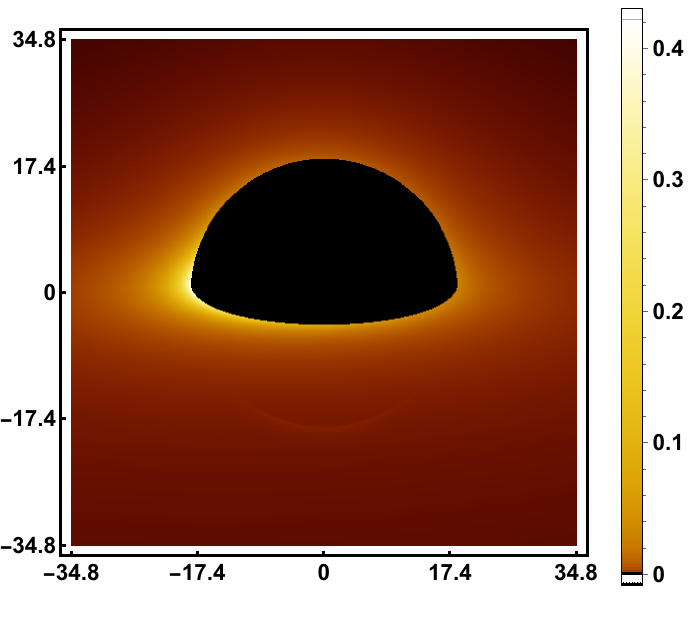}}
	
	\caption{Optical images of the neutron star illuminated by a thin accretion disk. We fix $k=-0.44$, $p_0=0.09$, $\beta_{\rm{fov}}=20^\circ$, and $r_o=200$.}
	\label{fig5}
\end{figure}

We present the optical images and redshift factor maps of the neutron star and compare the images with the black hole shadow. In Fig.~\ref{fig5}, we fix $k=-0.44$, $p_0=0.09$, $\beta_{\rm{fov}}=20^\circ$, and $r_o=200$ and vary the stellar radius $R$ and the observer inclination $\theta_o$. The color scale shows the intensity, with white marking its maximum. The dark region traces the stellar contour because the surface absorbs incident light. In all panels, the intensity peaks near the stellar surface and falls rapidly farther from the star. At $\theta_o=0^\circ$, the contour is circular. When $\theta_o$ increases to $20^\circ$, it remains nearly circular, and Doppler effects due to the relative motion make the left side slightly brighter than the right. At $\theta_o=75^\circ$, the contour becomes cap-shaped and the left side is much brighter than the right. The apparent size of the contour also increases with the stellar radius $R$.

\begin{figure}[!h]
	\centering
	
	\subfigure[$k=-0.43$]{\includegraphics[width=0.24\textwidth]{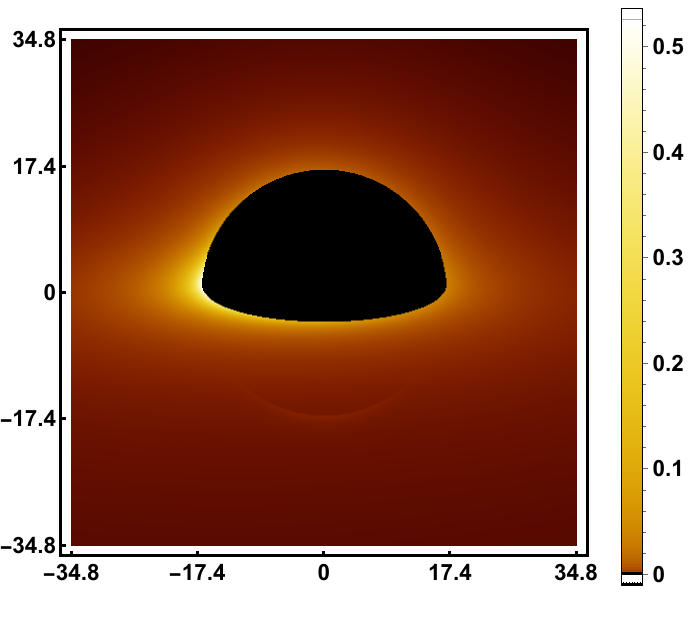}}
	\subfigure[$k=-0.31$]{\includegraphics[width=0.24\textwidth]{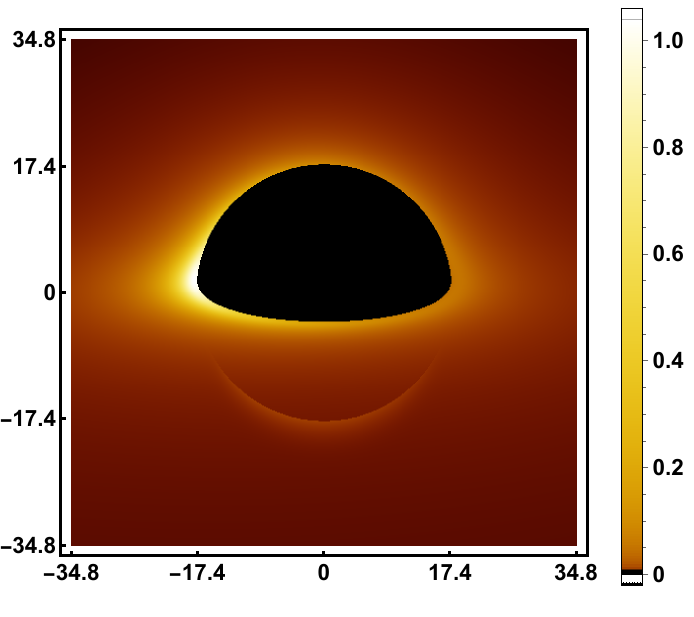}}
	\subfigure[$k=-0.18$]{\includegraphics[width=0.24\textwidth]{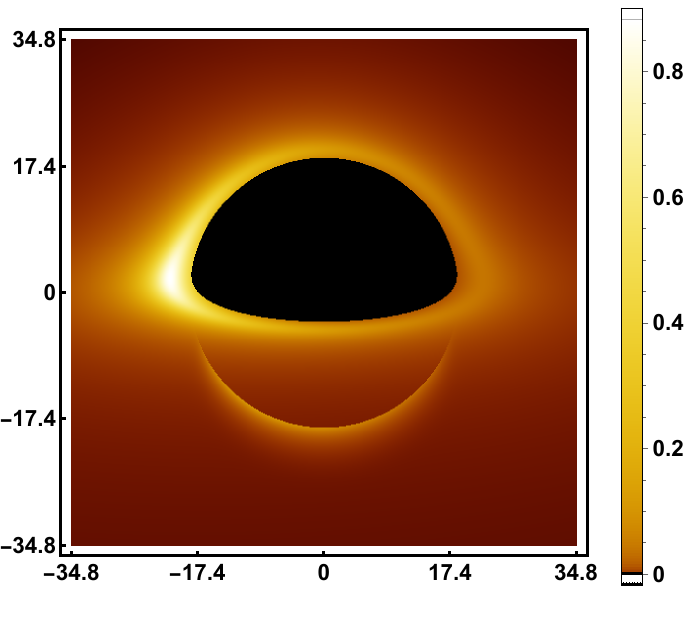}}
	
	\caption{Optical images of the neutron star illuminated by a thin accretion disk. We fix $R=14.6$, $p_0=0.12$, and $\beta_{\rm{fov}}=20^\circ$. The observer parameters are $r_o=200,\theta_o=75^\circ$.}
	\label{fig6}
\end{figure}

In Fig.~\ref{fig6}, we fix $R=14.6$, $p_0=0.12$, $\beta_{\rm{fov}}=20^\circ$, $r_o=200$, and $\theta_o=75^\circ$ and examine the effect of the dimensionless parameter $k$. At this high inclination, the contour is cap-shaped, and Doppler effects enhance the intensity on the left. The contour expands as $k$ increases. A crescent-shaped arc appears below the contour in every panel and becomes more pronounced as $k$ increases. This arc is the lensed image formed by rays that cross the equatorial plane twice.

\begin{figure}[!h]
	\centering
	\subfigure[$\theta_o=20^\circ$, NS]{\includegraphics[width=0.24\textwidth]{t5.pdf}}
	\subfigure[$\theta_o=20^\circ$, BH]{\includegraphics[width=0.24\textwidth]{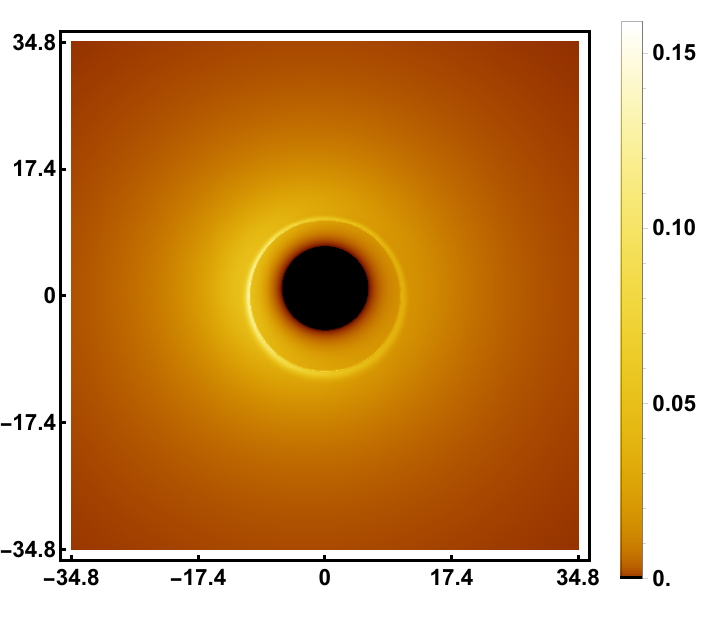}}
	\subfigure[$\theta_o=75^\circ$, NS]{\includegraphics[width=0.24\textwidth]{t6.pdf}}
	\subfigure[$\theta_o=75^\circ$, BH]{\includegraphics[width=0.24\textwidth]{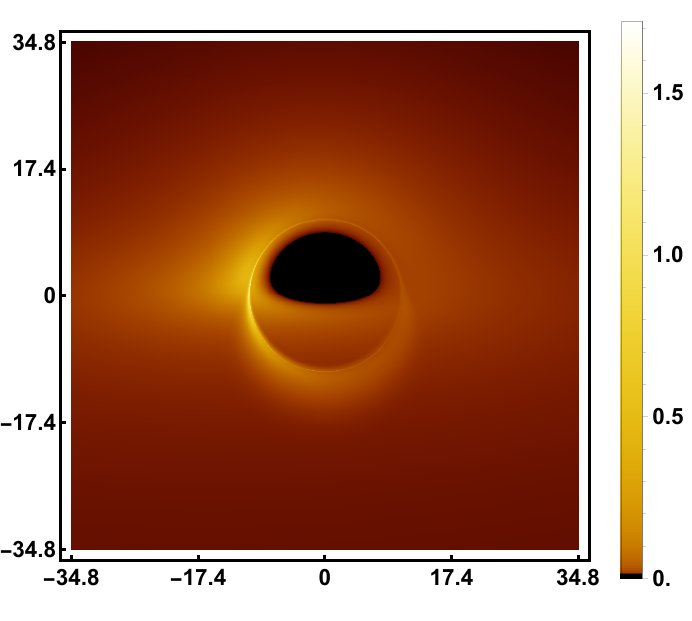}}
	
	\caption{Comparison of the optical images of a neutron star (NS) and a Schwarzschild black hole (BH). The neutron star parameters are $R=14.6$, $p_0=0.09$, and $k=-0.44$. All panels use the same mass $M=2.044$, observer distance $r_o=200$, and field of view $\beta_{\rm fov}=20^\circ$.}
	\label{fig7}
\end{figure}

Fig.~\ref{fig7} compares the optical images of a neutron star and a Schwarzschild black hole in the thin accretion disk model. All panels show a central region of reduced intensity. For the neutron star, this region results from absorption at the stellar surface in our model. For the black hole, this region arises from the presence of the event horizon. At the same mass, the greater compactness of the black hole leads to a smaller central dark region. At a low observer inclination ($\theta_o=20^\circ$), the black hole image is brightest at the photon ring surrounding the central dark region, while the neutron star image is brightest near the stellar surface. At a high observer inclination ($\theta_o=75^\circ$), the images have similar overall shapes. In both images, the dark region is cap-shaped, the emission is brighter to its left than to its right, and a crescent-shaped arc appears below it. However, the central dark region is substantially larger in the neutron star image. The arc in its lensed image is incomplete and harder to discern than the complete, clearly visible photon ring in the black hole image. These differences arise in part because the stellar surface intercepts rays that would approach the unstable circular null orbit around a black hole of the same mass, as illustrated in Fig.~\ref{fig:ray_trajectories}.

\begin{figure}[!h]
	\centering
	\subfigure[$R=12.6,\theta_o=0^\circ$]{\includegraphics[width=0.24\textwidth]{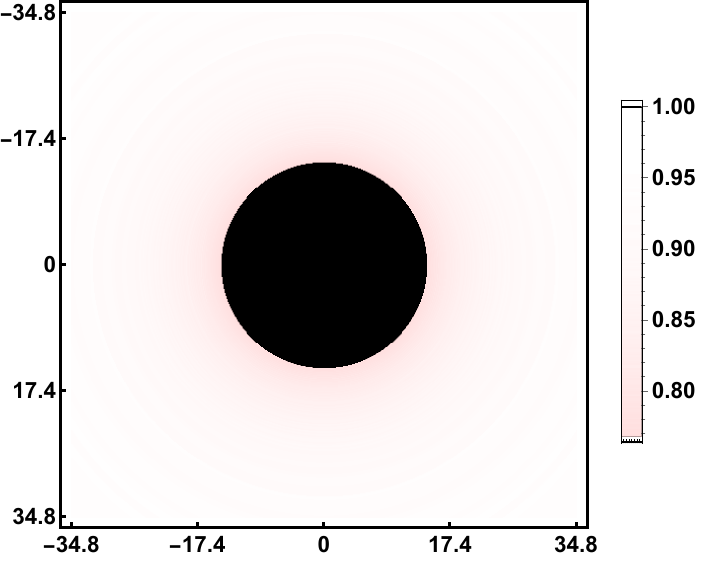}}
	\subfigure[$R=14.6,\theta_o=0^\circ$]{\includegraphics[width=0.24\textwidth]{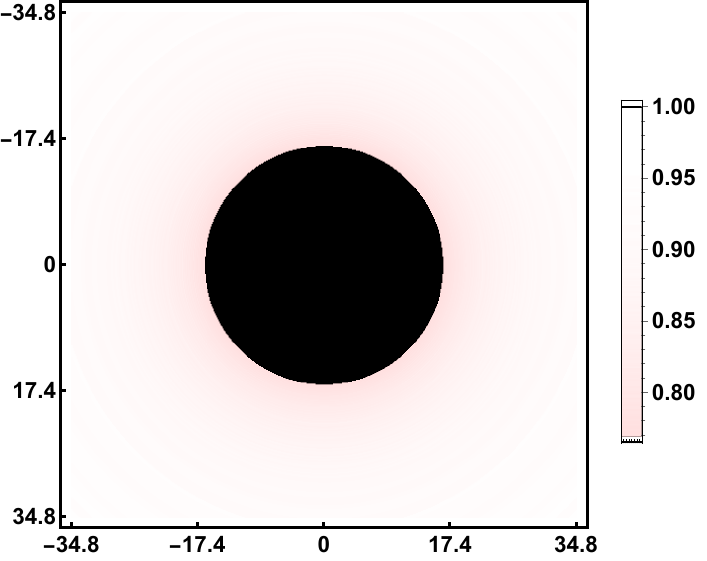}}
	\subfigure[$R=15.95,\theta_o=0^\circ$]{\includegraphics[width=0.24\textwidth]{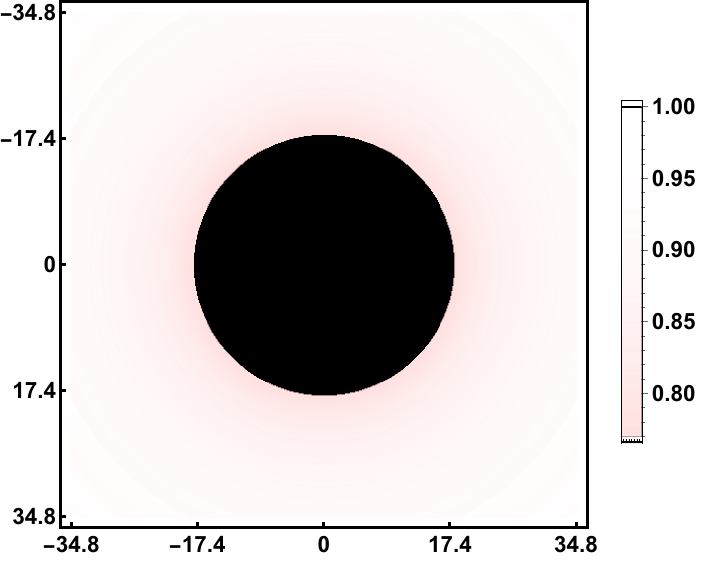}}
	
	\subfigure[$R=12.6,\theta_o=20^\circ$]{\includegraphics[width=0.24\textwidth]{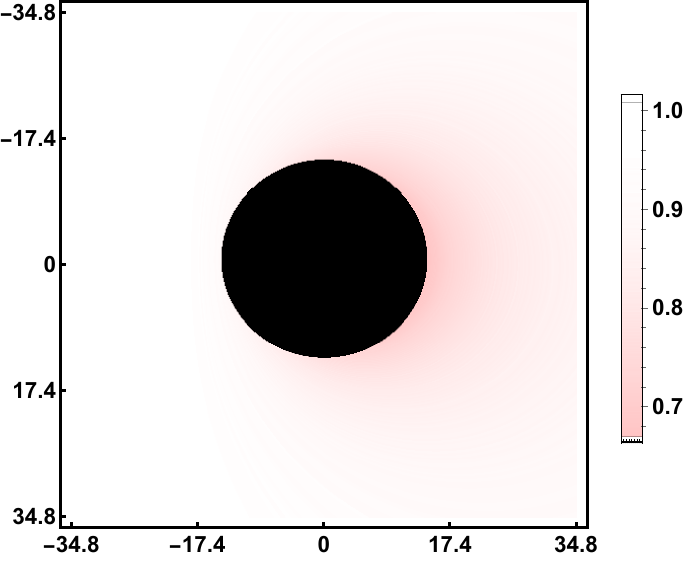}}
	\subfigure[$R=14.6,\theta_o=20^\circ$]{\includegraphics[width=0.24\textwidth]{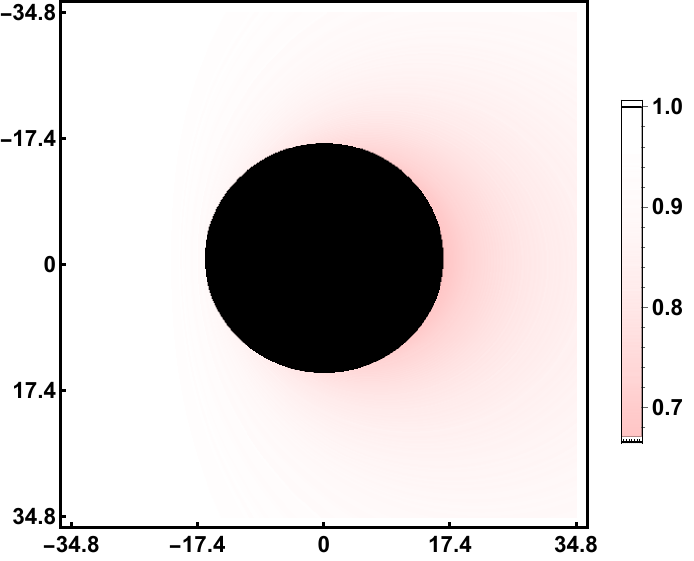}}
	\subfigure[$R=15.95,\theta_o=20^\circ$]{\includegraphics[width=0.24\textwidth]{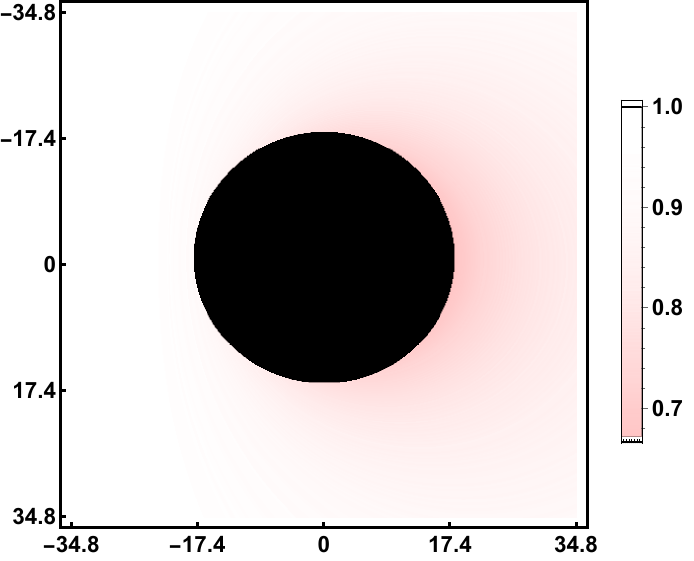}}
	
	\subfigure[$R=12.6,\theta_o=75^\circ$]{\includegraphics[width=0.24\textwidth]{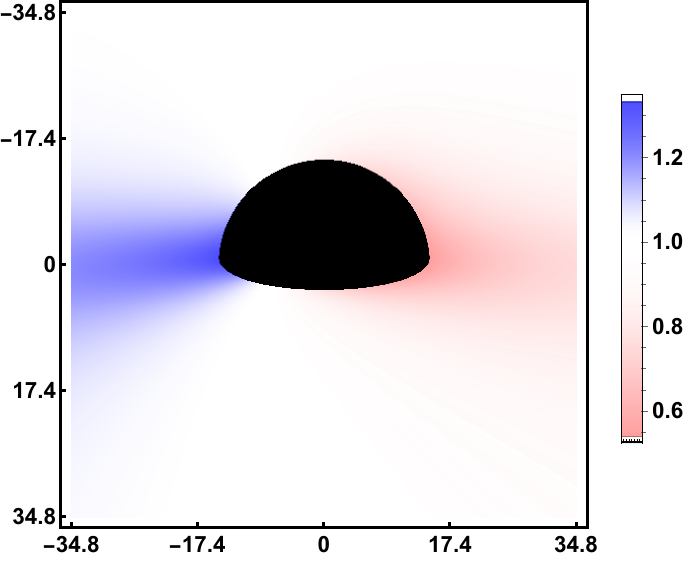}}
	\subfigure[$R=14.6,\theta_o=75^\circ$]{\includegraphics[width=0.24\textwidth]{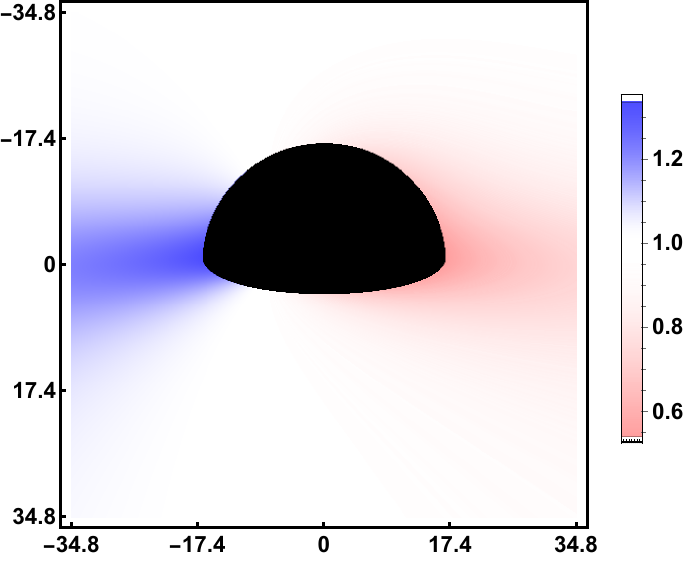}}
	\subfigure[$R=15.95,\theta_o=75^\circ$]{\includegraphics[width=0.24\textwidth]{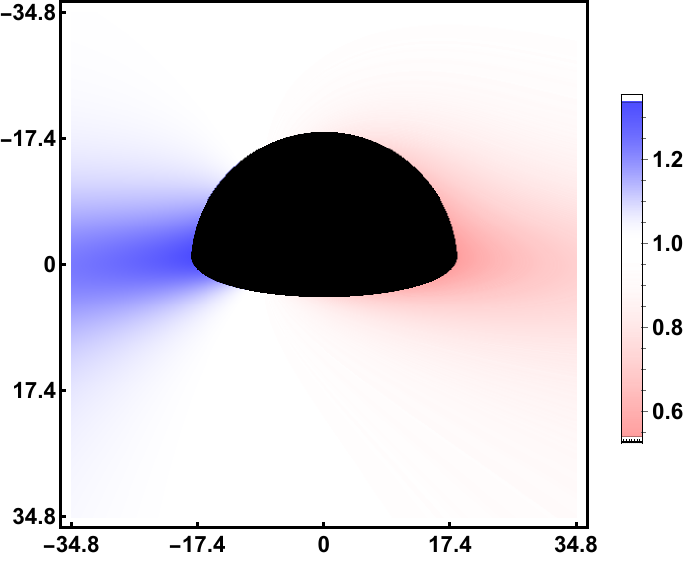}}
	
	\caption{Redshift factor maps for a neutron star illuminated by a thin accretion disk. Red and blue indicate redshift and blueshift, respectively. The parameters are the same as in Fig.~\ref{fig5}.}
	\label{fig8}
\end{figure}

\begin{figure}[!h]
	\centering
	\subfigure[$k=-0.43$]{\includegraphics[width=0.24\textwidth]{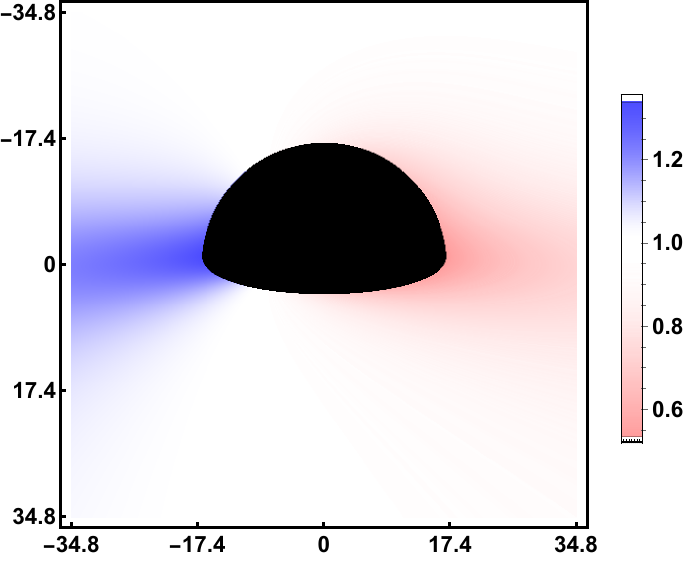}}
	\subfigure[$k=-0.31$]{\includegraphics[width=0.24\textwidth]{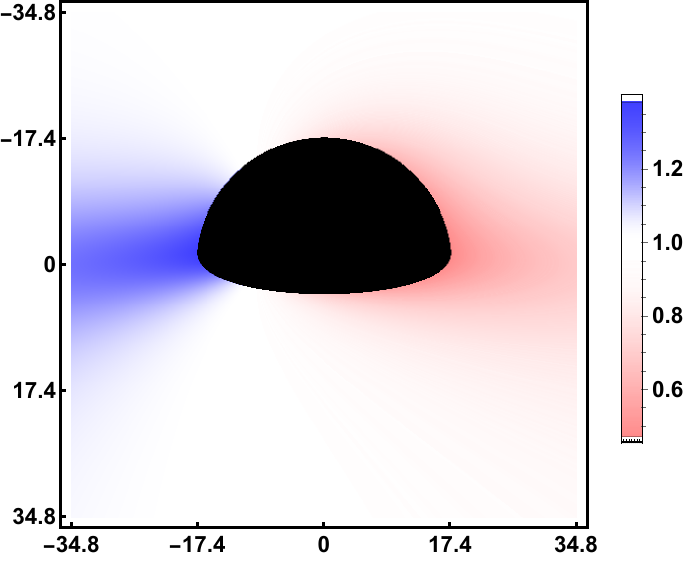}}
	\subfigure[$k=-0.18$]{\includegraphics[width=0.24\textwidth]{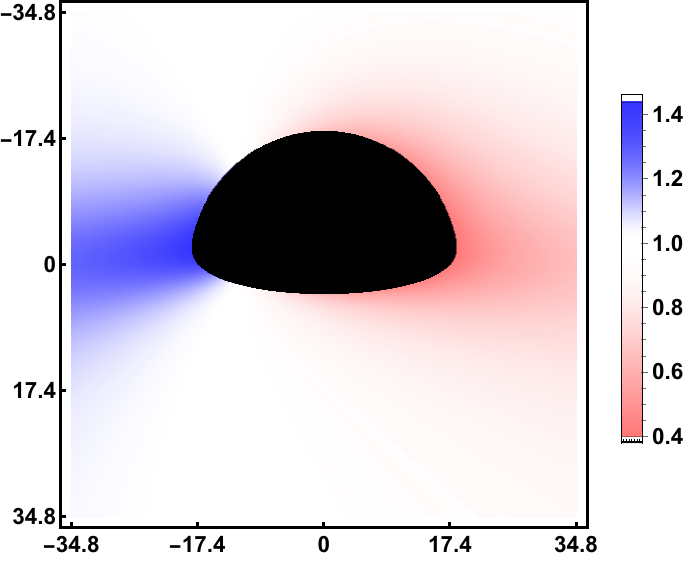}}
	
	\caption{Redshift factor maps for a neutron star illuminated by a thin accretion disk. Red and blue indicate redshift and blueshift, respectively. We use the same parameters as in Fig.~\ref{fig6}.}
	\label{fig9}
\end{figure}

Figs.~\ref{fig8} and \ref{fig9} show the redshift factor maps for the same parameters as in Figs.~\ref{fig5} and \ref{fig6}. Red and blue indicate redshift and blueshift, respectively. The colorbar uses a linear scale to represent the magnitude of the shift. At low observer inclinations, the maps show only redshift, primarily due to gravitational redshift. The Doppler effect grows stronger as $\theta_o$ increases. A pronounced blueshift then develops on the left, corresponding to the brighter side of the images in Figs.~\ref{fig5} and \ref{fig6}. This occurs because the disk material on that side moves toward the observer, producing a Doppler blueshift that offsets gravitational redshift. On the other side, Doppler redshift adds to gravitational redshift. The asymmetry grows with $\theta_o$. Increasing $k$ also slightly strengthens the blueshift.

\section{Conclusion}\label{sec5}

In astronomical observations, different compact objects may produce similar optical images. We therefore systematically examined the optical images of a class of anisotropic neutron stars described by an analytical solution and compared them with those of a Schwarzschild black hole. The stellar model is an exact solution of the Einstein equations based on physically reasonable forms for the metric potentials and radial pressure. These choices make the physical interpretation of the model clearer. We first obtained the interior metric components and matched them continuously to those of the exterior Schwarzschild metric at the stellar surface. We considered two illumination models, a celestial light source and a thin accretion disk in the equatorial plane. Guided by observational estimates of neutron star radii, we examined the effects of stellar radius $R$, the dimensionless parameter $k$, and observer inclination $\theta_o$ on the optical images. We also analyzed the spatial distribution of the redshift factor.

To isolate gravitational effects, we assumed in the ray tracing calculations that the stellar surface absorbs every ray that reaches it. For a neutron star, which lacks an event horizon, this assumption yields a slightly lower intensity than in the ideal case while still retaining the main optical features. When the star is illuminated by a celestial light source, the image shows a black stellar contour and an Einstein ring produced by strong gravitational lensing. Increasing either $R$ or $k$ enlarges the contour and increases the ring radius. In this static, spherically symmetric spacetime, the celestial background shows no effects of frame dragging. The overall appearance resembles the shadow of a static black hole.

With a thin accretion disk, the images show a distinct region of reduced intensity. As $\theta_o$ increases, the stellar contour changes from circular to cap-shaped. Increasing either $R$ or $k$ enlarges the contour. The neutron star image is brightest near the stellar surface, while the black hole image peaks at the photon ring. The optical images therefore differ substantially at low observer inclinations. At high inclinations, the neutron star and Schwarzschild black hole have similar optical appearances. Both show a cap-shaped dark region, higher intensity on the left, and a crescent-shaped arc below the dark region. However, the neutron star image has a larger central dark region and an incomplete, less distinct lensed arc. The redshift factor also depends strongly on the observer inclination $\theta_o$. At $\theta_o=0^\circ,20^\circ$, the images show only redshift. At $\theta_o=75^\circ$, the Doppler effect produces a pronounced blueshift, which becomes slightly stronger as $k$ increases.

The optical images and redshift factor maps provide potential ways to distinguish neutron stars from black holes in high-resolution observations. The differences in their optical images are particularly pronounced at low observer inclinations. In future work, we will use GRMHD simulations to model more realistic accretion disk structures and examine different equations of state. These calculations could help clarify the properties of compact objects.


\cleardoublepage

\vspace{10pt}
\noindent {\bf Acknowledgments}

\noindent
This work is supported by the National Natural Science Foundation of China (Grant Nos. 12375043, 12575069), Chongqing Normal University Fund Project (Grant No. 26XLB001), Natural Science Foundation of Chongqing (Grant No. CSTB2026NSCQ-GPX1302), and Science and Technology Research Program of Chongqing Municipal Education Commission (Grant Nos. KJZDK-202600503, KJQN-202603305).

\bibliographystyle{utphys} 
\bibliography{biblio} 

\end{document}